\documentclass[11pt]{article}
\usepackage[margin=1.05in]{geometry}
\usepackage{amsmath,amssymb,amsthm}
\usepackage{graphicx}
\usepackage{booktabs}
\usepackage[colorlinks=true,linkcolor=blue,citecolor=blue,urlcolor=blue]{hyperref}
\usepackage{microtype}
\usepackage{placeins}
\usepackage{caption}
\newtheorem{theorem}{Theorem}
\newtheorem{conjecture}{Conjecture}
\newcommand{\eps}{\varepsilon}
\newcommand{\magg}{m_{\mathrm{agg}}}
\newcommand{\meff}{m_{\mathrm{eff}}}
\newcommand{\Mtilde}{\widetilde M}

\title{Why the truncated higher-order short-pulse equation works:\\
dispersion dominates the $O(\eps^2)$ correction}
\author{Levent Kurt\\[4pt]
\small Science Department, Borough of Manhattan Community College,\\
\small The City University of New York\\
\small E-mail: \href{mailto:Levent.Kurt82@login.cuny.edu}{Levent.Kurt82@login.cuny.edu}}
\date{}

\begin{document}
\maketitle

\begin{abstract}
A higher-order short-pulse equation (HSPE), derived in earlier work, adds to the short-pulse equation (SPE) an $O(\eps^2)$ correction made of one linear term, $L_1$, and three nonlinear terms, $N_1$--$N_3$. Simulations there showed that $L_1$ is larger than the nonlinear terms, even for Sakovich breathers close to the loop singularity, and that keeping $L_1$ alone (the truncated HSPE) gives most of the benefit of the full correction. Here we explain both observations. An envelope--carrier expansion gives closed-form small-$m$ scaling laws for the correction ratios (the size of each nonlinear term relative to $L_1$), all controlled by a single nonlinearity parameter $\delta(m)=\frac{8}{3}m^2(1-m^2)$, and the nonsingularity threshold $m_s=\sin(\pi/8)$ imposes the exact bound $\delta\le1/3$. We prove that the breather amplitude never exceeds $4m$, so the breakdown at the loop threshold is a slope singularity rather than an amplitude blow-up. Computations across the nonsingular range and breathing cycle confirm that each nonlinear term stays below $L_1$; together they partly cancel, reducing their combined size about threefold. Non-vanishing low-frequency moments of the pulse make the correction's antiderivatives non-decaying, so a spectral cutoff is needed. At the operating point of that work, $(m,\eps)=(0.35,0.4)$, the omitted nonlinear terms are a few percent of the leading SPE terms, comparable to the next linear correction $M$, of order $\eps^4$. Computations with Matsuno multi-breather solutions support an analogous bound through collisions. Simulations show that $L_1$ produces most of the correction's effect on both pulse speed and shape, except when large $\eps$ and a near-threshold pulse combine. Compared with the wave equation, the truncated HSPE keeps nearly all of the complete correction's improvement, its remaining error lying in arrival time rather than pulse form. Since $L_1$ is the next term of the exact linear dispersion relation, the truncated HSPE is the SPE with its dispersion corrected to the next order.
\end{abstract}

\section{Introduction}
The short-pulse equation (SPE) was derived by Sch\"afer and Wayne as an asymptotic model for few-cycle optical pulses in cubic nonlinear media \cite{SchaeferWayne}. For ultra-short pulses it plays the role that the nonlinear Schr\"odinger equation plays for broad pulses. The SPE is integrable \cite{SakovichIntegrable}, it has exact solitary-wave (breather) solutions \cite{SakovichSoliton} and multi-breather solutions \cite{Matsuno}, and these coherent structures persist approximately in the underlying nonlinear wave equation. The SPE has been rigorously justified for small-norm solutions over controlled propagation distances \cite{PelinovskySchneider}, and wave-breaking criteria mark out its strongly nonlinear regime \cite{LiuPelinovskySakovich}. Related work includes the regularized short-pulse equation \cite{Costanzino} and short-pulse perturbation theory \cite{FarnumKutz}. None of these studies, however, addresses the question we consider here: which higher-order terms matter, and when the higher-order equation can safely be truncated.

The SPE approximation degrades over long propagation distances. Earlier work \cite{KCS} therefore used renormalization-group methods \cite{CGO,CJSW,CGO1996} to derive the higher-order short-pulse equation
\begin{equation}\label{eq:hspe}
-2A_{\kappa\phi}=\chi_0A+\chi_3(A^3)_{\phi\phi}+\eps^2N(A),
\end{equation}
where $\phi=(t-x)/\eps$ is the fast retarded coordinate and $\kappa=\eps x$ the slow propagation variable \cite{KCS}. Following \cite{KCS}, we write the susceptibilities in the reduced equations as factors rather than the susceptibility operators of \cite{KCS} (Sec.~\ref{sec:nlw}), with the corresponding low-frequency cutoff applied numerically (Sec.~\ref{sec:dyn}), and we write the correction in integrated form,
\begin{equation}\label{eq:intN}
-\int_{-\infty}^{\phi}N(A)(\tilde\phi)\,d\tilde\phi=L_1+N_1+N_2+N_3.
\end{equation}
With $I[f](\phi)=\int_{-\infty}^{\phi}f(s)\,ds$, integrating Eq.~\eqref{eq:hspe} once in $\phi$ gives the integrated HSPE
\begin{equation}\label{eq:integrated}
A_\kappa=-\frac12\left[\chi_0I[A]+\chi_3(A^3)_\phi\right]+\frac{\eps^2}{2}(L_1+N_1+N_2+N_3),
\end{equation}
so the sum in Eq.~\eqref{eq:intN} is exactly the $O(\eps^2)$ term of the integrated equation. Setting $\eps=0$ gives the SPE, and keeping only $L_1$ in the correction gives the truncated HSPE. The four terms are
\begin{align}
L_1&=\frac{\chi_0^2}{4}I^3[A], \label{eq:L1}\\
N_1&=\frac{\chi_0\chi_3}{4}I[A^3], \label{eq:N1}\\
N_2&=\frac{3\chi_0\chi_3}{4}A^2I[A], \label{eq:N2}\\
N_3&=\frac{3\chi_3^2}{4}A^2(A^3)_\phi. \label{eq:N3}
\end{align}
Where needed, the antiderivative is regularized spectrally.

Two numerical observations were reported in \cite{KCS}. First, for Sakovich solitons, even close to the loop singularity, the linear term $L_1$ was larger than the three nonlinear terms. Second, among the reduced models we compared, a truncated HSPE that keeps only $L_1$ performed nearly as well as the full HSPE. By the full HSPE we mean Eq.~\eqref{eq:hspe} with the complete $O(\eps^2)$ correction $L_1+N_1+N_2+N_3$, but without the next-order linear term $M$ of order $\eps^4$ discussed in Sec.~\ref{sec:validity}. We refer to two parameter choices from \cite{KCS} by the label ``KCS'', as in the figures and in Table~\ref{tab:coll}. The KCS point is the one-soliton operating point $(m,\eps)=(0.35,0.4)$ propagated to $x=51.2$, and the KCS set is the two-soliton solution with $a=(0.10,0.16)$, $b=(0.5,0.8)$, $\lambda=(10,0)$ and $\mu=(0,0)$ (the two-breather example of \cite{Matsuno}, shifted in $\lambda_1$).

Here we explain both observations and determine where the truncation can be trusted. In Sec.~2 we set up the normalization and prove a sharp amplitude bound for the Sakovich breather. In Sec.~3 we show that, for small $m$, the size of each nonlinear term relative to $L_1$ (the correction ratios) follows simple scaling laws in one parameter $\delta(m)$, which measures the strength of the nonlinearity. The nonsingularity threshold limits this parameter to $\delta_{\max}=1/3$. We then check $L_1$ dominance directly at 28 values of $m$, with a 64-phase cycle sweep at each value and 128-phase/doubled-resolution checks at selected near-threshold points, measure the sign cancellation among the nonlinear terms, analyse the low-frequency moments and compare two antiderivative conventions, and construct an $(m,\eps)$ validity map whose dependence on the cutoff we quantify. In Sec.~4 we give numerical evidence that a similar bound holds through soliton collisions. In Sec.~5 we test the truncation dynamically and find that $L_1$ accounts for most of the dynamical effect of the correction. Sec.~6 discusses the results and concludes, and Appendix~\ref{app:methods} summarizes the numerical methods.

\section{Preliminaries and normalization}\label{sec:prelim}
As in \cite{KCS} we take the susceptibilities $\chi_0=2$ and $\chi_3=1/3$. With these values the normalized SPE soliton can be used for $A$ without rescaling. The substitution $U=A$, $X=\phi$, $T=-\kappa$ brings the leading SPE into its normalized form. We write $(X,T)$ when we discuss exact SPE solutions and $(\phi,\kappa)$ when we discuss the HSPE. The Sakovich parametric solution is \cite{SakovichSoliton}
\begin{align}
U&=4mn\,\frac{m\sin\psi\sinh\varphi+n\cos\psi\cosh\varphi}{m^2\sin^2\psi+n^2\cosh^2\varphi}, \label{eq:solitonU}\\
X&=Y+2mn\,\frac{m\sin2\psi-n\sinh2\varphi}{m^2\sin^2\psi+n^2\cosh^2\varphi}, \label{eq:solitonX}
\end{align}
with
\begin{equation}
\varphi=m(Y+T),\qquad \psi=n(Y-T),\qquad n=\sqrt{1-m^2},\qquad 0<m<m_s\equiv\sin\frac{\pi}{8}.
\end{equation}
The profile is a breather: its shape is periodic in a co-moving frame, and it moves at unit speed.

\paragraph{Scaling symmetry.} If $u(x,t)$ solves the normalized SPE, then so does $s^{-1}u(sx,t/s)$ \cite{SakovichSoliton}. All four integrated correction terms scale as $s^{-4}$ (each factor of $A$ and each antiderivative contributes a factor $s^{-1}$, and each derivative a factor $s$), so every correction ratio $R_i=\|N_i\|_\infty/\|L_1\|_\infty$ is independent of the scale.

\begin{theorem}[Sharp global amplitude bound]\label{thm:amp}
For every nonsingular Sakovich breather with $0<m<m_s$,
\[
|U(X,T)|\le4m\quad\text{for all }X,T,
\]
and the bound is sharp: $\sup_{X,T}|U|=4m$.
\end{theorem}
\begin{proof}
Write $s=\sin\psi$, $c=\cos\psi$, $S=\sinh\varphi$, and $C=\cosh\varphi$. The desired inequality reduces to
\[
m^2s^2+n^2C^2\ge n|msS+ncC|.
\]
Moreover,
\begin{align*}
m^2s^2+n^2C^2\mp n(msS+ncC)
&=\left(ms\mp\frac n2S\right)^2+n^2\left(C^2-\frac{S^2}{4}\mp cC\right)\\
&\ge\left(ms\mp\frac n2S\right)^2+\frac{n^2}{4}(3C-1)(C-1)\ge0,
\end{align*}
using $\mp cC\ge-C$ and $S^2=C^2-1$. Equality requires $\varphi=0$ and $\sin\psi=0$. Since $\varphi=m(Y+T)$ and $\psi=n(Y-T)$, the maximizing phases satisfy $Y=-T$ and $2nT\in\pi\mathbb Z$, giving $U=\pm4m$.
\end{proof}
As $m$ approaches the loop threshold, the profile steepens until its slope becomes infinite \cite{SakovichSoliton}, while its amplitude stays bounded by $4m$. This is analogous to wave breaking in the SPE, where the slope of a solution becomes unbounded in finite time while the solution itself stays bounded \cite{LiuPelinovskySakovich}. For small $m$ the breather is approximately $4m\,\mathrm{sech}(m\phi)\cos(n\phi)$ \cite{SakovichSoliton}, so its amplitude is close to $4m$; Theorem~\ref{thm:amp} shows that $4m$ is the exact maximum for every nonsingular $m$.

\section{Static theory: why $L_1$ dominates}\label{sec:static}
\subsection{Envelope--carrier ratio laws}
In the small-$m$ envelope--carrier limit \cite{SakovichSoliton},
\begin{equation}
A(\phi)\approx4m\,\mathrm{sech}(m\phi)\cos(n\phi).
\end{equation}
For a pulse of amplitude $a$ and carrier frequency $\omega_0$, the linear term $\chi_0A$ has size of order $\chi_0a$ and the nonlinear term $\chi_3(A^3)_{\phi\phi}$ has size of order $\chi_3a^3\omega_0^2$; their ratio defines $\delta$, which we evaluate with the exact Sakovich amplitude $a=4m$ (Theorem~\ref{thm:amp}) and carrier frequency $\omega_0=n$. We thus define the envelope--carrier nonlinearity parameter
\begin{equation}\label{eq:delta}
\delta(m)=\left.\frac{\chi_3a^2\omega_0^2}{\chi_0}\right|_{a=4m,\,\omega_0=n}=\frac83m^2(1-m^2).
\end{equation}
This parameter measures the characteristic balance between the nonlinear and linear terms. To leading order in $m$, the envelope--carrier approximation gives the correction ratios $R_i$ as simple functions of $\delta$ alone:
\begin{align}
\frac{\|N_1\|_\infty}{\|L_1\|_\infty}&=\frac23\delta,\label{eq:r1law}\\
\frac{\|N_2\|_\infty}{\|L_1\|_\infty}&=\frac{2}{\sqrt3}\delta,\label{eq:r2law}\\
\frac{\|N_3\|_\infty}{\|L_1\|_\infty}&\approx2.576\,\delta^2.\label{eq:r3law}
\end{align}
These scaling laws are exact as $m\to0$; at finite $m$ they are leading-order approximations, and Sec.~3.2 quantifies their accuracy near threshold. The same calculation shows that $N_3$ has the opposite sign to $N_1+N_2$ near the envelope maximum. This anticipates the cancellation discussed below, and it agrees with the different sign structures visible in Fig.~\ref{fig:terms}.

Since $m^2(1-m^2)$ increases over the whole nonsingular interval and $m_s^2(1-m_s^2)=1/8$, we obtain the exact cap
\begin{equation}
\delta(m)\le\delta_{\max}=\frac13.
\end{equation}
Near threshold, however, the pulse steepens and the exact ratios move away from the small-$m$ scaling laws. The cap alone therefore does not prove that $L_1$ dominates for the whole family, and we check this numerically.

\subsection{Numerical check, cycle maxima, finite-$m$ enhancement, and cancellation}
\begin{figure}[tbp]
\centering
\includegraphics[width=0.82\textwidth]{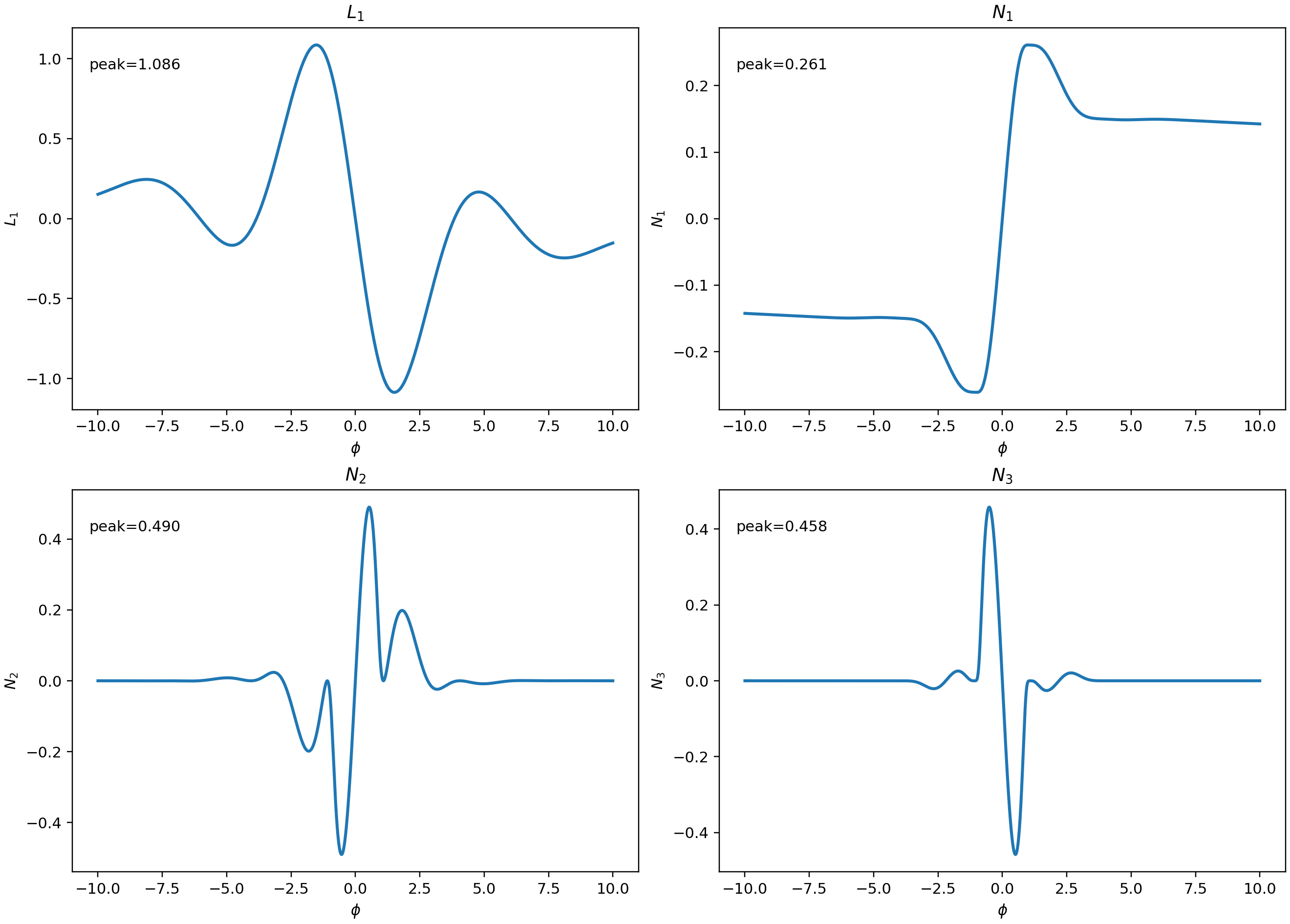}
\caption{The four integrated HSPE correction terms on the exact Sakovich breather at $m=0.35$ and the amplitude-maximizing phase $T=0$ ($\chi_0=2$, $\chi_3=1/3$), computed with spectral inverse derivatives (zero mode removed, no hard low-frequency cutoff). $L_1$ is the largest term, and near the pulse centre $N_3$ has the opposite sign to $N_1$ and $N_2$, so the nonlinear terms partly cancel. The step-like profile of $N_1$ reflects the nonzero mean of $A^3$; $L_1$ has a step of equal size and opposite sign, so their sum has none (Sec.~3.3).}
\label{fig:terms}
\end{figure}

\begin{figure}[tbp]
\centering
\includegraphics[width=\textwidth]{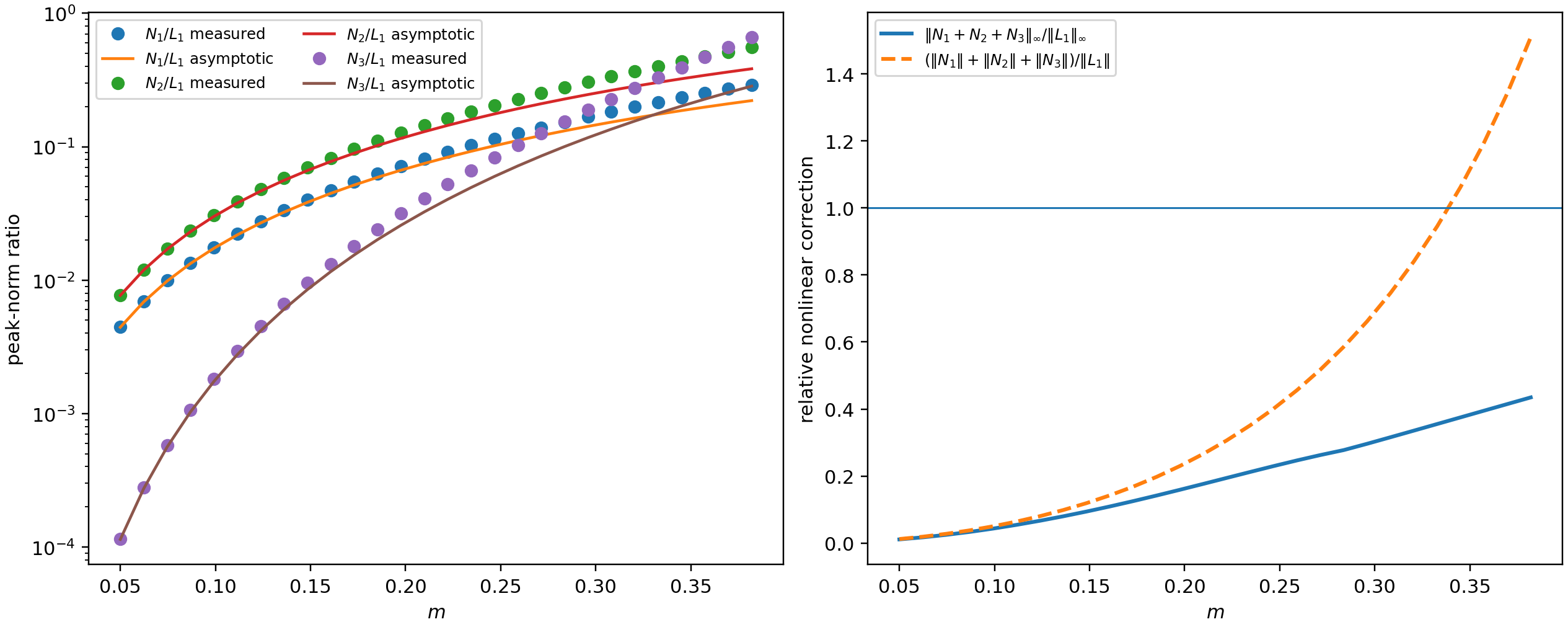}
\caption{Left: peak-norm ratios for the exact Sakovich family (markers) and the small-$m$ scaling laws (lines). Right: sign cancellation makes the combined nonlinear correction much smaller than the sum of its parts. Both panels use the amplitude-maximizing phase $T=0$; the cycle maxima are given in the text.}
\label{fig:ratios}
\end{figure}

We evaluated Eqs.~\eqref{eq:L1}--\eqref{eq:N3} spectrally on the exact Sakovich profile for 28 values of $m\in(0.05,0.382)$, on domains spanning 30 envelope e-foldings. We define
\[
R_i(m,T)=\frac{\|N_i(A_{m,T})\|_\infty}{\|L_1(A_{m,T})\|_\infty},
\qquad
R_i^{\max}(m)=\max_T R_i(m,T).
\]
Here $A_{m,T}$ is the Sakovich profile with parameter $m$ at phase $T$, so $R_i(m,T)$ extends the correction ratios of Sec.~2 to every point of the breathing cycle, and $R_i^{\max}$ is their worst case. We write $R_{\rm sum}$ for the combined ratio $\|N_1+N_2+N_3\|_\infty/\|L_1\|_\infty$, defined in the same way. Figure~\ref{fig:terms} shows the four terms on the exact breather at $m=0.35$ and $T=0$. Figure~\ref{fig:ratios} shows $R_i(m,0)$, at the amplitude-maximizing phase $T=0$. We computed the cycle maxima from 64 uniformly spaced phases at every $m$, and checked them with 128 phases and doubled resolution at $m=0.35,0.371,0.379,0.382$. The cycle maxima stay below unity everywhere. At $m=0.35$,
\[
(R_1^{\max},R_2^{\max},R_3^{\max},R_{\rm sum}^{\max})\approx(0.246,0.487,0.422,0.460),
\]
and at $m=0.382$ they are approximately $(0.292,0.619,0.661,0.534)$. Near threshold, the 128-phase/doubled-resolution checks change these maxima only in the fourth significant digit.

To compare the $T=0$ values $R_i^{\rm exact}(m)\equiv R_i(m,0)$ with the small-$m$ scaling laws, we define the enhancement factor
\[
\mathcal E_i(m)=\frac{R_i^{\rm exact}(m)}{R_i^{\rm small\text{-}m\,approx.}(m)}.
\]
At $m=0.05$ the enhancement factors are 1.005, 1.006, and 1.013, and at $m=0.35$ they are 1.26, 1.36, and 1.99 for $N_1,N_2,N_3$, respectively. The corresponding exact ratios at $m=0.35$ are $R_i(0.35,0)\approx0.24$, 0.45, 0.42, so even with these enhancements each nonlinear term stays well below $L_1$. Because the terms have different signs, the combined nonlinear correction is much smaller than the sum of the individual peak norms: $\|N_1+N_2+N_3\|_\infty$ is smaller by a factor of about 2.9 at $m=0.35$ and about 3.5 near threshold.

\subsection{Low-frequency structure, antiderivative conventions, and the role of the cutoff}\label{sec:lowfreq}
Repeated antiderivatives can leave non-decaying tails, so the computed ratios depend on how the antiderivative is defined; here we show that the dominance of $L_1$ does not.

We denote the moments of the pulse by
\begin{equation}
\mu_j=\int_{-\infty}^{\infty}\phi^jA(\phi)\,d\phi.
\end{equation}
For any localized SPE solution $\mu_0=\mu_1=0$ (shown below), while for the Sakovich breather $\mu_2$ is generally nonzero. For a localized field,
\[
I^3[A](\phi)=\frac12\int_{-\infty}^{\phi}(\phi-s)^2A(s)\,ds
\]
so beyond the pulse
\[
I^3[A](\phi)=\frac12(\mu_0\phi^2-2\mu_1\phi+\mu_2)\to\frac{\mu_2}{2}.
\]
Likewise,
\[
I^4[A](\phi)=\frac16(\mu_0\phi^3-3\mu_1\phi^2+3\mu_2\phi-\mu_3)
\]
beyond the pulse. With only $\mu_0=\mu_1=0$, the next differentiated linear term therefore grows linearly whenever $\mu_2\ne0$, and its integrated form $\Mtilde\propto I^5[A]$, used in Sec.~\ref{sec:validity}, grows quadratically.

The tails of $L_1$ and $N_1$ are not independent. Integrating the SPE over a localized solution against $1$, $\phi$ and $\phi^2$ gives $\mu_0=\mu_1=0$ and $\chi_0\mu_2+2\chi_3\int A^3\,d\phi=0$. Hence, beyond the pulse, $L_1\to\chi_0^2\mu_2/8$ while $N_1\to\frac{\chi_0\chi_3}{4}\int A^3\,d\phi=-\chi_0^2\mu_2/8$: the two tails are equal and opposite. The complete $O(\eps^2)$ correction is therefore localized, whereas the truncated correction $L_1$ retains a constant tail.

Removing the zero Fourier mode from a spectral inverse derivative is not, in general, the same as changing an integration constant. If the input has a nonzero mean $\langle f\rangle$ over the periodic domain, the inverse with the zero mode removed solves $g_\phi=f-\langle f\rangle$, so it differs from the lower-limit antiderivative by a compensating linear ramp. Repeated inverse derivatives produce higher-order polynomial backgrounds of the same kind whenever successive means or moments do not vanish. Among the nonlocal terms, this difference therefore matters for $L_1$ and $N_1$, whose integrands have nonzero moments ($\mu_2$ and $\int A^3\,d\phi$), but not for $N_2$, since $\int A\,d\phi=0$.

Table~\ref{tab:conventions} compares the ratios computed with spectral inverse derivatives (zero mode removed, no hard cutoff) and with direct repeated integration from $-\infty$ on a converged finite interval.

\begin{table}[h]
\centering
\caption{Correction ratios under the two antiderivative conventions.}
\label{tab:conventions}
\begin{tabular}{llccc}
\hline
$m$ & Convention & $R_1$ & $R_2$ & $R_3$\\
\hline
0.35 & spectral & 0.2405 & 0.4512 & 0.4216\\
0.35 & from $-\infty$ & 0.3395 & 0.3920 & 0.3662\\
0.382 & spectral & 0.2912 & 0.5570 & 0.6607\\
0.382 & from $-\infty$ & 0.4132 & 0.4602 & 0.5458\\
\hline
\end{tabular}
\end{table}

So $L_1$ stays dominant under both conventions; with direct integration from $-\infty$, all three ratios stay below 0.55 even at $m=0.382$. In \cite{KCS} these terms were evaluated by FFT, with the low-frequency singularity removed by the susceptibility cutoff, so the spectral approach, rather than repeated cumulative integration on a finite interval, is the one that matches those computations.

With the matched cutoff of \cite{KCS}, $\omega_c=\eps\sqrt{\chi_0}=0.4\sqrt2\approx0.566$, at $m=0.35$ the peak norms change by about 14.7\% for $\|L_1\|_\infty$ and 21.5\% for $\|N_1\|_\infty$, but only about 1.4\% for $\|N_2\|_\infty$, relative to the calculation with only the zero mode removed; $\|N_3\|_\infty$, which contains no antiderivative, is unchanged. The differentiated term $M\propto I^4[A]$ behaves differently: without a cutoff its norm grows secularly with the size of the computational domain, so it has no domain-independent cutoff sensitivity and we do not quote one. For the crossover in Sec.~\ref{sec:validity} we instead use the integrated term $\Mtilde\propto I^5[A]$, which matches the integrated form of $D$, with an explicitly stated cutoff.

\subsection{A validity map based on the integrated vector field}\label{sec:validity}
We now ask how large the omitted terms are compared with what drives the evolution, and how they compare with the next term that even the full HSPE neglects. The answer is a few percent at the KCS point, and the comparison with the next term depends on the low-frequency regularization.

Since $L_1,N_1,N_2,N_3$ appear in the integrated HSPE, their size should be compared with the leading term of the same integrated equation, the SPE vector field. We define
\begin{equation}
G(A)=\chi_0I[A]+\chi_3(A^3)_\phi,\qquad D(A)=N_1+N_2+N_3.
\end{equation}
Then
\[
A_\kappa=-\frac12G(A)+\frac{\eps^2}{2}[L_1+D(A)],
\]
and we define the validity measure
\begin{equation}
 e_{\rm VF}(m,\eps)=\eps^2\frac{\|D(A_m)\|_\infty}{\|G(A_m)\|_\infty},
\end{equation}
the size of what the truncation drops relative to the SPE vector field that drives the evolution, evaluated on the profile at the amplitude-maximizing phase $T=0$. At the KCS point it is only $e_{\rm VF}\approx0.0288$ for the fixed cutoff $\omega_c=0.15$ used in the dynamical tests (about 0.0269 if $G$ is replaced by $G-\eps^2L_1$, corresponding to the vector field of the truncated HSPE), and $0.0227$ for the matched cutoff.

The next linear correction, which \cite{KCS} adds to Eq.~\eqref{eq:hspe} at order $\eps^4$, is $M=(\chi_0^3/8)I^4[A]$. To compare it with $D(A)$ in the same integrated equation we use
\begin{equation}
\Mtilde(A)=I[M(A)]=\frac{\chi_0^3}{8}I^5[A],
\end{equation}
and define the crossover
\begin{equation}
\eps_\times(m)=\sqrt{\frac{\|D(A_m)\|_\infty}{\|\Mtilde(A_m)\|_\infty}},
\end{equation}
at which the two have equal size (also evaluated at $T=0$); at any $\eps$ their ratio is $(\eps/\eps_\times)^2$. At $m=0.35$, $\eps_\times\approx0.371$ for the fixed cutoff and $\approx0.52$ for the matched one, so at $\eps=0.4$ the neglected term $\eps^4\Mtilde$ is about 1.16 and 0.60 times the omitted nonlinear terms, respectively (Table~\ref{tab:validity}).

\begin{table}[h]
\centering
\caption{Validity measure and crossover at the KCS point $(m,\eps)=(0.35,0.4)$ for the two cutoff conventions, evaluated at $T=0$. The values are converged under grid refinement (Appendix~\ref{app:methods}).}
\label{tab:validity}
\begin{tabular}{lccc}
\hline
Cutoff & $e_{\rm VF}(0.35,0.4)$ & $\eps_\times(0.35)$ & $(0.4/\eps_\times)^2$\\
\hline
fixed, $\omega_c=0.15$ (dynamical tests) & 0.0288 & 0.371 & 1.16\\
matched, $\omega_c=0.4\sqrt2\approx0.566$ & 0.0227 & $\approx0.52$ & $\approx0.60$\\
\hline
\end{tabular}
\end{table}

\begin{figure}[tbp]
\centering
\includegraphics[width=0.90\textwidth]{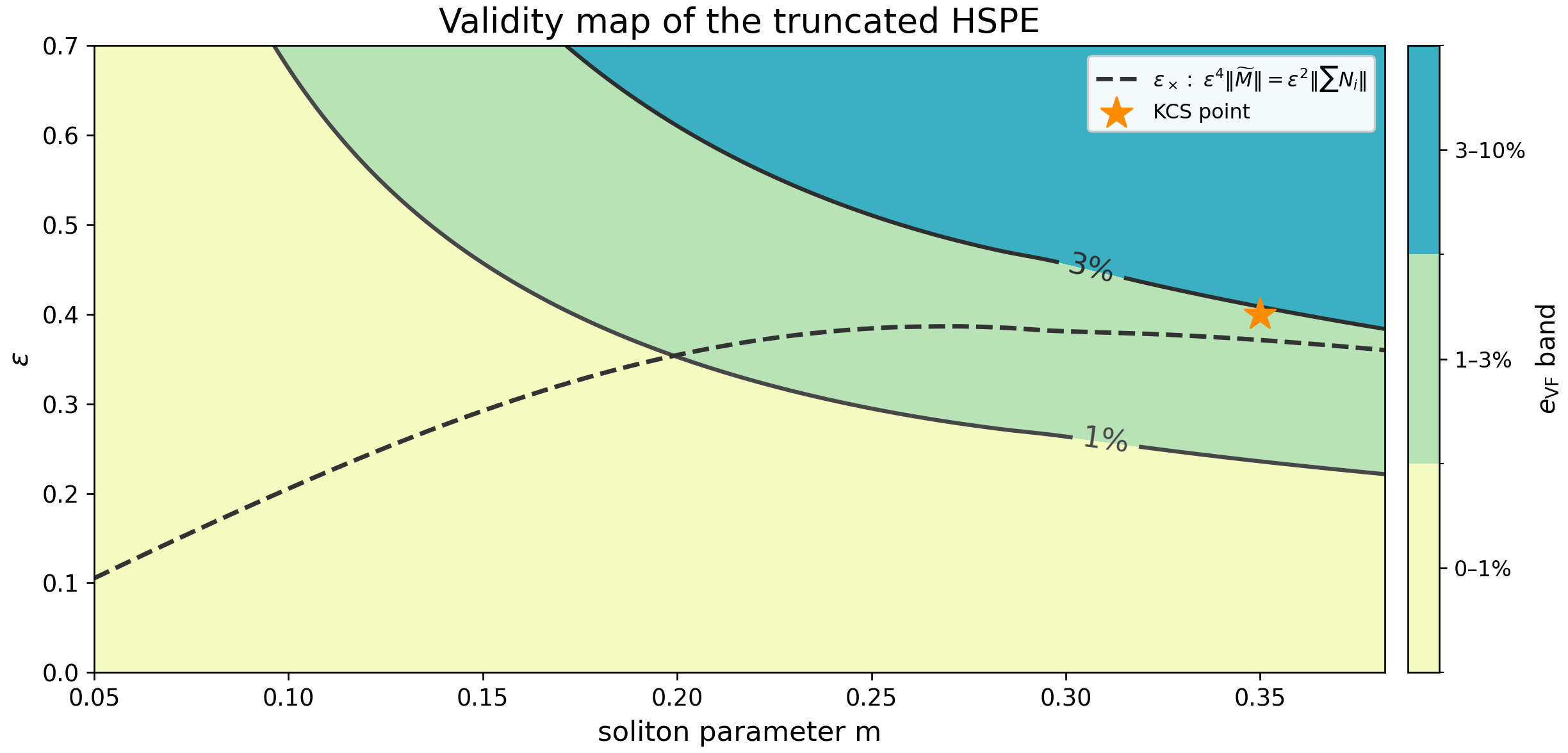}
\caption{Validity map of the truncated HSPE based on the validity measure $e_{\rm VF}$. The filled bands show 0--1\%, 1--3\%, and 3--10\% omission, and the solid contours mark 1\% and 3\%. The dark dashed curve is the crossover between the integrated $\eps^4\Mtilde$ term and the $\eps^2$ nonlinear correction for the fixed cutoff $\omega_c=0.15$; it is computed on a common Fourier grid aligned to the cutoff, so that the number of retained low-frequency modes does not jump as $m$ varies. The orange star marks the KCS operating point $(m,\eps)=(0.35,0.4)$. The result for the physically matched cutoff is given in Table~\ref{tab:validity}.}
\label{fig:map}
\end{figure}

Thus the omitted nonlinear correction is only a few percent of the SPE vector field, while its comparison with the next linear term depends on the regularization: the KCS point lies above the crossover for the fixed cutoff but below it for the matched one, so the finite-$\eps$ crossover should be read as a diagnostic, not as a universal physical threshold. Figure~\ref{fig:map} extends this picture over the $(m,\eps)$ plane, showing $e_{\rm VF}$ and the crossover $\eps_\times(m)$ for the fixed cutoff.

\section{The multi-soliton sector: an aggregate bound through collisions}\label{sec:multi}
\subsection{Breathers and the nonsingularity constraint}
Matsuno's one-breather solution \cite{Matsuno} of the normalized SPE, with parameters $(a,b)$, is a rescaled Sakovich soliton. By the scaling symmetry, its scale-invariant shape properties are those of the Sakovich breather with
\begin{equation}
\meff=\frac{a}{\sqrt{a^2+b^2}}=\sin\theta,\qquad \tan\theta=\frac ab.
\end{equation}
Its nonsingularity condition $\meff<\sin\frac\pi8$ is therefore equivalent to $a/b<\tan\frac\pi8=\sqrt2-1$ \cite{Matsuno}. The nonsingularity condition for multi-breathers conjectured in \cite{Matsuno} from the asymptotic splitting of the solution, $\sum_ja_j/b_j<\sqrt2-1$, and used in \cite{KCS}, has the same form with $a/b$ replaced by $\sum_ja_j/b_j$, and so suggests the aggregate parameter
\begin{equation}
\magg=\sin\left(\arctan\sum_j\frac{a_j}{b_j}\right)<\sin\frac\pi8,
\end{equation}
which reduces to $\meff$ for a single breather. Since $\magg$ measures how close the whole solution is to the singular threshold, we conjecture that a collision is never worse than a single breather at $\magg$. Because a breather oscillates internally, the natural one-soliton reference for such a collision bound is the maximum correction ratio over the breathing cycle.

\begin{conjecture}[Aggregate bound]\label{conj:agg}
For every nonsingular multi-breather solution and every time, with $R_i(t)$ evaluated on the full multi-breather field,
\[
R_i(t)\le\max_{\mathrm{cycle}}R_i^{\mathrm{1-sol}}(\magg),\qquad i=1,2,3,\mathrm{sum}.
\]
\end{conjecture}

\subsection{Numerical evidence}
\begin{figure}[tbp]
\centering
\includegraphics[width=\textwidth]{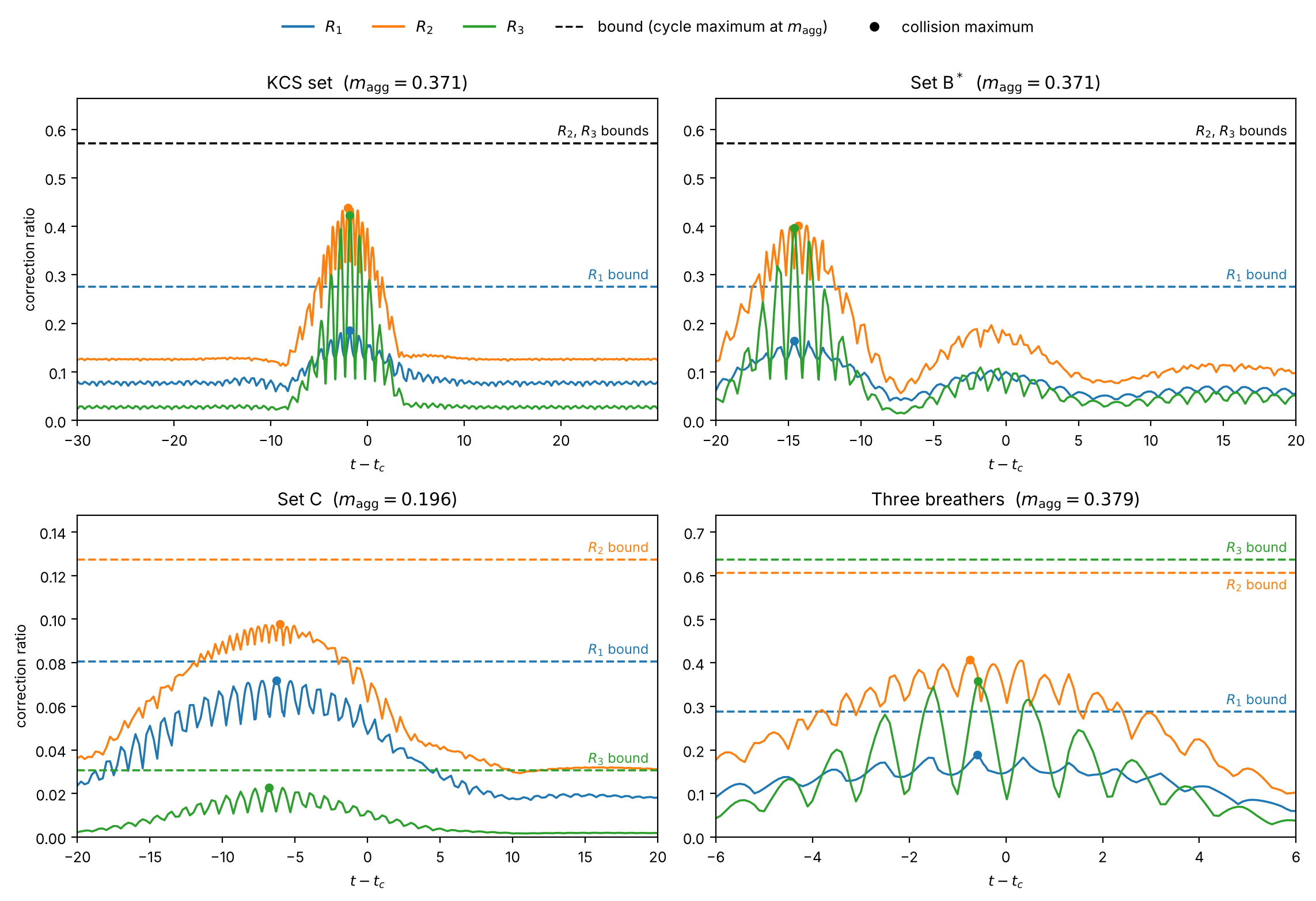}
\caption{Correction ratios of the full multi-breather field through the collisions (solid lines) and the aggregate single-soliton cycle-maximum bounds (dashed); dots mark the collision maxima listed in Table~\ref{tab:coll}. Far from the collision the ratios are set by the separated breathers; the rapid oscillation of the ratios follows the breathing of the pulses. The sets are as in Table~\ref{tab:coll}.}
\label{fig:coll}
\end{figure}

We evaluated exact Matsuno two-breather solutions, summing the tau functions in an overflow-safe way. For Matsuno's one-breather solution the code reproduces the corresponding Sakovich ratios and the expected scaling to numerical accuracy. We first consider the KCS set. Two further cases use the same carriers and phases as the KCS set: set B$^*$, with $a=(0.05,0.24)$, has the same aggregate parameter as the KCS set but splits it unequally between a weak and a strong breather ($a_j/b_j=0.1$ and $0.3$), and set C, with $a=(0.05,0.08)$, lies further from the threshold ($\sum_ja_j/b_j=0.2$). For each case we first scanned a window of at least $\pm20$ around the nominal collision time $t_c$, estimated from the initial positions $\lambda_j$ and the free speeds $c_j=1/(a_j^2+b_j^2)$. The window must be wide because this estimate ignores the offset of each envelope peak and the interaction between the breathers, so the actual collision, and with it the maximum of the ratios, can occur well before $t_c$, as in set B$^*$ at $t-t_c\approx-14.5$. We then refined the scan with $\Delta t\le0.025$ near the peaks. In all three collisions the ratios stay below the aggregate single-soliton cycle maxima (Table~\ref{tab:coll} and Fig.~\ref{fig:coll}). The closest approach to a bound is $R_1$ in set C.

\begin{table}[tbp]
\centering
\caption{Collision maxima compared with the single-soliton cycle-maximum bounds at the aggregate parameter, for the three two-breather sets and the three-breather test of Sec.~\ref{sec:three}. Set B$^*$ has the same aggregate parameter as the KCS set, split unequally between its breathers.}
\label{tab:coll}
\small
\setlength{\tabcolsep}{4pt}
\begin{tabular}{lccccc}
\toprule
set & $a_j/b_j$ (summed: $\Sigma$) & $\magg$ & collision max $(R_1,R_2,R_3)$ & bound & max/bound\\
\midrule
KCS & $0.2+0.2$ & 0.371 & $(0.186,0.438,0.423)$ & $(0.2755,0.5718,0.5701)$ & $(67,77,74)\%$\\
B$^*$ & $0.1+0.3$ & 0.371 & $(0.164,0.402,0.397)$ & $(0.2755,0.5718,0.5701)$ & $(60,70,70)\%$\\
C & $0.1+0.1$ & 0.196 & $(0.072,0.098,0.023)$ & $(0.0806,0.1273,0.0306)$ & $(89,77,74)\%$\\
three & $0.135+0.135+0.14$ & 0.379 & $(0.189,0.407,0.358)$ & $(0.2877,0.6067,0.6369)$ & $(66,67,56)\%$\\
\bottomrule
\end{tabular}
\end{table}

\subsection{Three-breather stress test near threshold}\label{sec:three}
As a harder test we let three breathers collide simultaneously close to the threshold, at $\Sigma=\sum_j a_j/b_j=0.41$, with
\[
(a_1/b_1,a_2/b_2,a_3/b_3)=(0.135,0.135,0.14),\qquad (b_1,b_2,b_3)=(0.5,0.65,0.8),
\]
and all phases $\lambda_j=\mu_j=0$.
This gives $\magg\approx0.379$, within about one percent of the singular threshold. The maxima are approximately
\[
(R_1,R_2,R_3,R_{\rm sum})=(0.189,0.407,0.358,0.361),
\]
and the corresponding aggregate cycle-maximum bounds are $(0.288,0.607,0.637,0.527)$, so the maxima reach about $(66,67,56,68)\%$ of the respective bounds. This near-threshold test (last row of Table~\ref{tab:coll} and lower right panel of Fig.~\ref{fig:coll}) therefore also supports Conjecture~\ref{conj:agg}.

\section{Dynamical validation}\label{sec:dyn}
As defined in the introduction, the full HSPE contains the complete $O(\eps^2)$ correction but not the term $M$. The omitted terms ($D=N_1+N_2+N_3$) are small in the equation, but this alone does not guarantee accurate solutions, because a small difference in the evolution can accumulate over the propagation distance; we therefore compare the models dynamically. As in \cite{KCS}, we integrate the reduced models in Fourier space, with the fourth-order exponential time-differencing Runge--Kutta scheme (ETDRK4) of Cox and Matthews \cite{CoxMatthews}, evaluating its coefficients by the contour-integral method of Kassam and Trefethen \cite{KT}. Because the linear Fourier symbol is imaginary, we keep the full complex contour averages. We dealias the nonlinear terms with the 2/3 rule. We test three points: P1 $=(m,\eps)=(0.35,0.4)$, the KCS operating point; P2 $=(0.38,0.6)$, a deliberately extreme test at large $\eps$; and P3 $=(0.20,0.4)$. All three reduced models (SPE, truncated and full HSPE) start from the same exact Sakovich profile $A_0$ at $T=0$ and use a common fixed cutoff $\omega_c=0.15$ rather than the matched $\eps\sqrt{\chi_0}$, so that the regularization is the same at all test points; at P2 the matched cutoff, $\approx0.85$, would also remove a substantial part of the pulse spectrum.

The cutoff can be placed in three ways. The first removes low frequencies only inside the inverse derivatives, which diverge at $\omega=0$: in $\chi_0I[A]$, $L_1$, $N_1$ and $N_2$. The second, which we use and call the $\chi$-terms convention, also removes them from the cubic derivative $(A^3)_\phi$, in the SPE term $\chi_3(A^3)_\phi$ and in $N_3$; this mirrors the susceptibility cutoff of \cite{KCS}, which acts on both the linear and the cubic susceptibility. The third additionally removes them from the full right-hand side of Eq.~\eqref{eq:integrated}, after the nonlinear products in $N_2$ and $N_3$ have been formed, since these products regenerate some low-frequency content. Each placement therefore removes more low-frequency content than the previous one; the sensitivity of the results to this choice is reported in Sec.~\ref{sec:nlw}.

\subsection{Early-time divergence}\label{sec:early}
If $A_{\rm full}$ and $A_{\rm tr}$ start from the same profile, then
\[
\partial_\kappa(A_{\rm full}-A_{\rm tr})=\frac{\eps^2}{2}D(A_0)
\]
initially, so the tangent-space prediction
\[
\gamma_0=\frac{\eps^2}{2}\frac{\|D(A_0)\|_2}{\|A_0\|_2}
\]
can be compared directly with the rate at which the two trajectories actually separate. Using an unconstrained linear fit of the relative separation $\|A_{\rm full}-A_{\rm tr}\|_2/\|A_0\|_2$ over $0\le\kappa\le1$, the measured rates are approximately 93\%, 87\%, and 95\% of the prediction $\gamma_0$ at P1--P3, respectively (Fig.~\ref{fig:dyn}, left).

\subsection{Velocity renormalization}\label{sec:velocity}
To measure the pulse velocity reproducibly, we define the pulse center as the $A^2$ centroid
\begin{equation}
 c_A(\kappa)=\frac{\int \phi\,A(\phi,\kappa)^2\,d\phi}{\int A(\phi,\kappa)^2\,d\phi},
\end{equation}
and the center offset relative to the exact unit-speed Sakovich reference as $\Delta c(\kappa)=c_A(\kappa)-c_{\rm ref}(\kappa)$. The excess speed is the slope $s$ of an unconstrained least-squares fit $\Delta c(\kappa)=s\kappa+b$ over $10\le\kappa\le20$, and $v=1+s$. We use the same definition and fit window at all three points.

The full-HSPE speeds are $1.0374$, $1.0395$, and $1.1867$ at P1, P2, and P3, while the truncated-HSPE speeds are $1.0426$, $1.0578$, and $1.1941$. The omitted nonlinear terms therefore reduce the excess speed by about 14\%, 46\%, and 4\% of the full-HSPE value, so the truncated model keeps approximately 114\%, 146\%, and 104\% of the full-HSPE excess speed (Fig.~\ref{fig:dyn}, left); the effect is substantial only at the extreme point P2. At fixed $m=0.35$, reducing $\eps$ from 0.4 to 0.2 changes the full-model excess speed by a factor of about 4.8 rather than exactly 4. Since $M$ is not included in these simulations, the deviation cannot be attributed to $M$. The larger factor is instead consistent with the $\eps^2$ terms acting on a pulse that they have themselves reshaped, which adds higher-order contributions to the speed.

The accumulated offset $\Delta c(\kappa_*)$ at the common comparison point $\kappa_*=20.5$ differs from the late-time excess speed, because $\Delta c(\kappa)$ is not linear in $\kappa$: it includes an early transient. Since $\kappa=\eps x$, $\kappa_*$ corresponds to $x=51.25\approx51.2$ at P1 and P3, but to $x\approx34.17$ at P2. The truncated model keeps approximately 121\%, 146\%, and 105\% of the full-HSPE offset at P1--P3, so it overshoots the full-HSPE offset at all three points. At P2 and P3 these values nearly coincide with the excess-speed values (146\% and 104\%), but at P1 the offset value is larger (121\% against 114\%), because the early transient displaces the truncated pulse more than the full one. At P1 the early transient accounts for a large part of the offset: for the full HSPE, steady motion at the excess speed 0.0374 gives only about 0.77 of $\Delta c(20.5)\approx1.35$, and the remainder is consistent with the fitted intercept of about 0.61.

\subsection{Shape}\label{sec:shape}
To compare shapes independently of position, we use the translation-aligned relative $L^2$ distance
\begin{equation}\label{eq:aligned}
 d(A,B)=\min_s\frac{\|A(\cdot+s)-B\|_2}{\|B\|_2},
\end{equation}
where minimizing over all shifts $s$ removes any difference in position, so that $d$ measures the remaining differences in shape, amplitude and breathing phase. Since the SPE lacks the whole $\eps^2$ correction and the truncated model lacks only $N_1$--$N_3$, $d(A_{\rm SPE},A_{\rm full})$ measures the total effect of the correction on the shape, and $d(A_{\rm tr},A_{\rm full})$ the effect of the omitted terms $N_1$--$N_3$. At $\kappa_*$ these are $d(A_{\rm SPE},A_{\rm full})\approx0.601$, $0.467$, and $0.184$ at P1--P3, and $d(A_{\rm tr},A_{\rm full})\approx0.144$, $0.334$, and $0.062$ (Fig.~\ref{fig:dyn}, center). At P1 and P3 the effect of the omitted terms is well below the total, whereas at P2 it is comparable to it. Thus, for the shape as for the excess speed (Sec.~\ref{sec:velocity}), the omitted terms matter most at P2.

\subsection{Comparison with the nonlinear wave equation}\label{sec:nlw}
Finally, at the KCS operating point P1, we compare the three reduced models with the nonlinear wave equation of \cite{KCS},
\begin{equation}
 u_{xx}=u_{tt}+\tilde\chi_0[u]+\tilde\chi_3[(u^3)_{tt}],
\end{equation}
where the susceptibility operators act in Fourier space as $\widehat{\tilde\chi_k[f]}(\omega)=\chi_k\hat f(\omega)\,H(|\omega|-\sqrt{\chi_0})$, $k=0,3$, with $H$ the Heaviside function \cite{KCS}; the step removes the band $|\omega|<\sqrt{\chi_0}$ in which the linear dispersion relation $k^2=\omega^2-\chi_0$ would give exponentially growing modes (Sec.~\ref{sec:disc}). Here all four models use this physically matched cutoff, which corresponds to $\omega_c=\eps\sqrt{\chi_0}\approx0.566$ in the reduced variables, instead of the fixed cutoff of the preceding tests. We evolve the wave equation in $x$ from the field and its $x$-derivative that the SPE breather has at $x=0$:
\begin{equation}
 u(0,t)=\eps A_0(t/\eps),\qquad u_x(0,t)=-A_{0,\phi}+\eps^2F_{\rm SPE}(A_0),
\end{equation}
where $F_{\rm SPE}(A)=-\frac12\left[\chi_0I[A]+\chi_3(A^3)_\phi\right]$ is the right-hand side of the integrated SPE, so the second condition uses the breather's own rate of change $A_\kappa$ at $x=0$. At $x=51.2$, i.e. $\kappa=\eps x=20.48$ (essentially $\kappa_*$), we convert each reduced solution back to the physical field, $u_{\rm model}(x,t)=\eps A_{\rm model}\big((t-x)/\eps,\eps x\big)$, and compare it with the wave-equation field through the relative error
\begin{equation}
 E_{\rm model}=\frac{\|u_{\rm model}(x,\cdot)-u_{\rm wave}(x,\cdot)\|_{L^2_t}}{\|u_{\rm wave}(x,\cdot)\|_{L^2_t}}.
\end{equation}
The raw errors are $E_{\rm SPE}=1.2292$, $E_{\rm tr}=0.2738$, and $E_{\rm full}=0.2082$, so the truncated model keeps $(E_{\rm SPE}-E_{\rm tr})/(E_{\rm SPE}-E_{\rm full})\approx93.6\%$ of the full HSPE's improvement over the SPE. This fraction does not change, to the precision quoted, when $\Delta\kappa$ is halved from 0.0025 to 0.00125; halving the wave-equation step from $\Delta x=0.008$ to 0.004 changes it from about 92.7\% to 93.6\%. Across the three cutoff placements (Sec.~\ref{sec:dyn}), this fraction ranges from 87.5\% to 94.7\%, so the truncated model keeps most of the improvement whichever placement is used.

\begin{figure}[tbp]
\centering
\includegraphics[width=\textwidth]{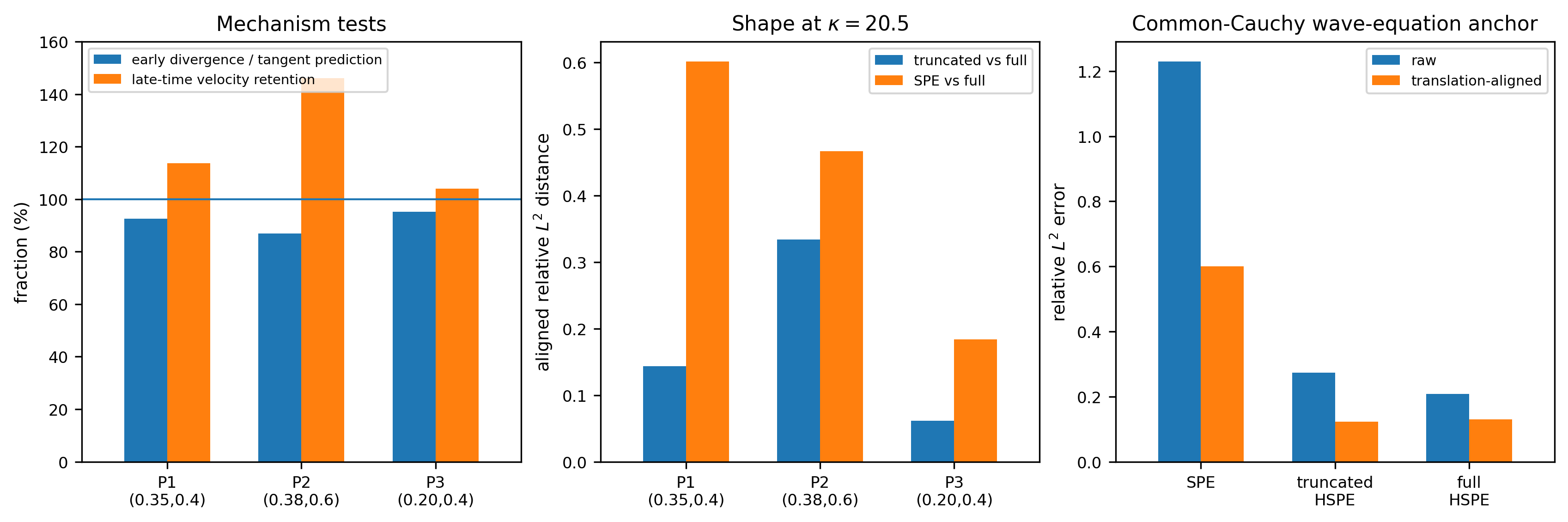}
\caption{Summary of the dynamical tests. Left: measured early divergence rates between the full and truncated models relative to the tangent-space prediction, and the fraction of the full-HSPE late-time excess speed kept by the truncated model. Center: translation-aligned shape distances to the full HSPE at $\kappa=20.5$. Right: raw and translation-aligned errors relative to the nonlinear wave equation.}
\label{fig:dyn}
\end{figure}

The aligned errors $d(u_{\rm model},u_{\rm wave})$ of Eq.~\eqref{eq:aligned} are approximately $0.600$, $0.122$, and $0.130$ (Fig.~\ref{fig:dyn}, right), so most of each raw error is a difference in position. The SPE has by far the largest raw error mainly because its pulse arrives early: since $\phi=(t-x)/\eps$, the positive excess speeds of the truncated and full HSPE (Sec.~\ref{sec:velocity}) correspond to slightly slower physical pulses, whereas the SPE pulse, lacking this $\eps^2$ correction, travels slightly faster. Even with the arrival time removed, the SPE's error remains about five times larger than those of the HSPEs, because it also misses the changes in shape and breathing phase produced by the correction (Sec.~\ref{sec:shape}). Omitting $N_1$--$N_3$ therefore costs accuracy only in arrival time, not in pulse form: the full HSPE's raw advantage over the truncated model disappears after alignment, where their errors are nearly equal.

\FloatBarrier

\section{Discussion and conclusions}\label{sec:disc}
The analysis (Secs.~\ref{sec:prelim}--\ref{sec:static}) explains why $L_1$ dominates. The nonsingularity condition itself limits how nonlinear a Sakovich breather can be: the correction ratios are controlled by the single parameter $\delta(m)$, which cannot exceed $1/3$, and the amplitude stays bounded by $4m$. As $m$ approaches the loop threshold $m_s=\sin(\pi/8)$, beyond which the profile becomes multivalued, the pulse steepens until its slope becomes infinite, while its height never exceeds $4m$ (Theorem~\ref{thm:amp}); the breakdown is thus a slope singularity rather than an amplitude blow-up. The moment structure of the pulse explains the non-decaying tails of the repeated inverse derivatives, and hence why a low-frequency cutoff is needed. Numerically, $L_1$ exceeds each nonlinear correction over the whole sampled nonsingular range and breathing cycle, and the nonlinear terms partly cancel, which reduces their combined size by about a factor of three. At the KCS operating point $(m,\eps)=(0.35,0.4)$ the omitted terms amount to about 3\% of the SPE vector field for the fixed cutoff, and 2.3\% for the matched one. For multi-breathers, the collision calculations (Sec.~\ref{sec:multi}) support the aggregate bound of Conjecture~\ref{conj:agg}, but it remains unproven.

The dynamical tests (Sec.~\ref{sec:dyn}) show that this static dominance carries over to the evolution. The truncated model reproduces the full-HSPE excess speed to within about 14\% at P1, the KCS point, and 4\% at P3 $=(0.20,0.4)$, and at both points the omitted terms change the shape much less than the correction as a whole. Against the nonlinear wave equation at the KCS point, it keeps about 94\% of the full HSPE's improvement over the SPE (88--95\% across the three cutoff placements), and its remaining disadvantage lies in arrival time rather than pulse form. The exception is the deliberately extreme point P2 $=(0.38,0.6)$, where the omitted terms change both the excess speed, by about 46\% of the full-HSPE value, and the shape substantially. In short, keeping $L_1$ alone is justified at the operating points tested, including close to the loop threshold; only when large $\eps$ and a near-threshold pulse combine, as at P2, do the omitted terms become important.

These results suggest a simple interpretation. $L_1$ produces most of the effect of the $\eps^2$ correction on both the velocity and the shape of the pulse, and the omitted nonlinear terms add a smaller correction to both. Against the wave equation at the KCS point, only their small effect on the velocity improves agreement; their reshaping brings no measurable gain. The next linear term $M$ is not negligible at finite $\eps$, but its size relative to the omitted terms depends on the regularization: at the KCS point the ratio is about 1.16 for the fixed cutoff and about 0.60 for the matched one, so the crossover is a diagnostic rather than a universal physical threshold.

The linear dispersion relation shows that $L_1$, like $M$, is a dispersive correction rather than a nonlinear one. For the linear part of the problem, the exact one-way dispersion relation $k=\operatorname{sgn}(\omega)\sqrt{\omega^2-\chi_0}$ has the high-frequency expansion $k=\omega-\chi_0/(2\omega)-\chi_0^2/(8\omega^3)-\chi_0^3/(16\omega^5)-\cdots$ for $|\omega|>\sqrt{\chi_0}$. The SPE linear term ($\chi_0I[A]$), $L_1$ and $M$ reproduce the second, third and fourth terms of this expansion, whereas $N_1$--$N_3$ are genuinely nonlinear and have no counterpart in it. The expansion diverges below the branch points $\omega=\pm\sqrt{\chi_0}$, where the uncut linear response would produce unstable modes; this is why \cite{KCS} switches the response off there, and in the scaled variables the branch points correspond to the matched cutoff $\eps\sqrt{\chi_0}$ (Sec.~\ref{sec:nlw}). The truncated HSPE is thus the SPE with its linear dispersion corrected to the next order, and its success without $N_1$--$N_3$ suggests that, when the short-pulse hierarchy is extended to more realistic media, an accurate treatment of the linear dispersion may matter at least as much as further nonlinear corrections.

Several questions remain open. The effect of the next dispersive term $M$, which \cite{KCS} found to improve the two-soliton evolution, should be tested dynamically, for instance on the pulse speed at finite $\eps$. A rigorous approximation theorem for the HSPE and its truncation, generalizing the numerical comparison of Sec.~\ref{sec:nlw}, is still lacking; it would require explicit low-frequency or moment conditions in place of the numerical cutoff. The aggregate collision bound needs a proof or a counterexample. In the longer term, it remains to find the HSPE's own breather-like solutions, rather than evolved SPE breathers, and to extend the analysis to realistic material dispersion and nonlinear response.

\section*{Acknowledgements}
The author thanks Tobias Sch\"afer for comments on, and a careful reading of, the manuscript. During this work the author used ChatGPT (GPT-5.5 and GPT-5.6, OpenAI) and Claude (Claude Fable~5 and Claude Opus~5.5, Anthropic) to assist with drafting and editing the manuscript, writing the numerical code, carrying out the numerical analysis, and developing and checking derivations and scientific arguments. The author reviewed, validated and critically assessed all AI-assisted outputs and takes full responsibility for the content of the manuscript.

\appendix
\makeatletter\renewcommand{\@seccntformat}[1]{Appendix \csname the#1\endcsname.\quad}\makeatother
\section{Numerical methods}\label{app:methods}
For the static analysis (Secs.~\ref{sec:prelim}--\ref{sec:static}), all quantities are computed on the exact parametric Sakovich breather, inverted numerically on domains of 30 envelope e-foldings on each side, with antiderivatives evaluated as spectral inverse derivatives (Sec.~\ref{sec:lowfreq}). For the crossover curve of Fig.~\ref{fig:map}, all profiles share a Fourier grid aligned with the cutoff ($L=48\pi/\omega_c$, $N=524288$); refining from $L=24\pi/\omega_c$, $N=131072$ changes $\eps_\times(0.35)$ from 0.3700 to 0.3712, and other values by less than $1.4\times10^{-3}$. For the collisions (Sec.~\ref{sec:multi}), the Matsuno profiles are evaluated with an overflow-safe summation of the tau functions.

For the dynamical tests (Sec.~\ref{sec:dyn}), the reduced models use 4096 Fourier points on $\phi\in[-80,80)$, with $\Delta\kappa\le0.01$ for the tests of Secs.~\ref{sec:early}--\ref{sec:shape} and $\Delta\kappa=0.00125$ for the comparison with the wave equation. The wave equation is solved pseudo-spectrally in $t$ with 8192 modes and dealiasing, and by leapfrog stepping in $x$ with $\Delta x=0.004$, started by a second-order Taylor step.

Code and data are available from the author on request.

\end{document}